\documentclass[sigconf,nonacm]{acmart}
\usepackage{multirow}
\usepackage{tikz}
\usepackage{fontawesome5}
\usetikzlibrary{arrows.meta,positioning,fit,backgrounds,calc}
\definecolor{ink}{HTML}{23272F}\definecolor{gray2}{HTML}{5C636E}\definecolor{line}{HTML}{C9CDD4}\definecolor{pale}{HTML}{F4F6F7}
\definecolor{llm}{HTML}{6B3FA0}\definecolor{llmL}{HTML}{EFE8F8}
\definecolor{dev}{HTML}{1F7A80}\definecolor{devL}{HTML}{D8EEEF}
\definecolor{who}{HTML}{2B5C9E}\definecolor{whoL}{HTML}{DCE8F7}
\definecolor{amb}{HTML}{B85F17}\definecolor{ambL}{HTML}{FBEBDD}
\definecolor{bad}{HTML}{B23A2E}\definecolor{badL}{HTML}{F9E4E1}\definecolor{good}{HTML}{3B8452}
\tikzset{sys/.style={x=1cm,y=1cm,line cap=round,line join=round,
  every node/.style={inner sep=0pt,outer sep=0pt},
  f/.style={font=\fontfamily{phv}\fontsize{7}{8.4}\selectfont,text=ink},
  fb/.style={f,font=\fontfamily{phv}\bfseries\fontsize{7}{8.4}\selectfont},
  g/.style={f,text=gray2},
  ttl/.style={f,font=\fontfamily{phv}\bfseries\fontsize{8.2}{9.6}\selectfont},
  ic/.style={font=\fontsize{10}{10}\selectfont},
  big/.style={font=\fontsize{17}{17}\selectfont},
  box/.style={rounded corners=3.5pt,line width=.8pt},
  chip/.style={f,rounded corners=2pt,inner xsep=3pt,inner ysep=2.6pt},
  say/.style={f,fill=whoL,rounded corners=3.5pt,inner xsep=4pt,inner ysep=3.4pt,align=center},
  flow/.style={line width=1.1pt,-{Stealth[length=4.5pt]},rounded corners=4pt},
  back/.style={flow,dash pattern=on 3pt off 2pt},
  lab/.style={f,align=center}}}
\newcommand{\sysBadge}[4]{\fill[white] (#1,#2) circle (.25);\fill[#3] (#1,#2) circle (.205);
  \node[font=\fontfamily{phv}\bfseries\fontsize{7.5}{7.5}\selectfont,text=white] at (#1,#2) {#4};}
\newcommand{\sysPerson}{%
  \definecolor{skin}{HTML}{D9A27A}\definecolor{hair}{HTML}{33272A}
  \fill[who!80] (-.68,-.92) .. controls (-.68,-.5) and (-.42,-.42) .. (-.16,-.38) -- (.16,-.38) .. controls (.42,-.42) and (.68,-.5) .. (.68,-.92) -- cycle;
  \fill[skin!88!black] (-.12,-.2)--(.12,-.2)--(.14,-.4) .. controls (.07,-.5) and (-.07,-.5) .. (-.14,-.4)--cycle;
  \fill[hair] (-.355,.0) .. controls (-.46,.62) and (.46,.62) .. (.355,.0) -- cycle;
  \fill[skin] (-.31,.12) .. controls (-.31,-.18) and (-.17,-.32) .. (0,-.32) .. controls (.17,-.32) and (.31,-.18) .. (.31,.12) .. controls (.26,.31) and (.1,.33) .. (-.06,.29) .. controls (-.17,.3) and (-.27,.25) .. (-.31,.12) -- cycle;
  \draw[black!65,line width=.6pt] (-.09,-.17) .. controls (-.04,-.215) and (.04,-.215) .. (.09,-.17);
  \fill[black!70] (-.385,.0) rectangle (-.29,.13);\fill[black!70] (.29,.0) rectangle (.385,.13);
  \fill[black!82] (-.34,.09) .. controls (-.34,.2) and (-.28,.215) .. (-.2,.215) -- (.2,.215) .. controls (.28,.215) and (.34,.2) .. (.34,.09) .. controls (.34,-.06) and (.26,-.085) .. (.17,-.085) .. controls (.09,-.085) and (.06,-.02) .. (0,-.02) .. controls (-.06,-.02) and (-.09,-.085) .. (-.17,-.085) .. controls (-.26,-.085) and (-.34,-.06) .. (-.34,.09) -- cycle;
  \shade[left color=dev!95!black,right color=cyan!45!dev,middle color=dev!70!cyan] (-.295,.085) .. controls (-.295,.16) and (-.25,.175) .. (-.19,.175) -- (.19,.175) .. controls (.25,.175) and (.295,.16) .. (.295,.085) .. controls (.295,-.025) and (.23,-.045) .. (.17,-.045) .. controls (.1,-.045) and (.07,.02) .. (0,.02) .. controls (-.07,.02) and (-.1,-.045) .. (-.17,-.045) .. controls (-.23,-.045) and (-.295,-.025) .. (-.295,.085) -- cycle;
  \fill[white,opacity=.4] (-.2,.155)--(-.11,.155)--(-.19,-.02)--(-.24,.0)--cycle;
  \fill[white,opacity=.25] (-.07,.155)--(-.035,.155)--(-.105,.01)--(-.13,-.02)--cycle;
}
\newcommand{\sysRobot}{%
  \draw[llm,line width=1.3pt] (0,.36)--(0,.56);\fill[llm] (0,.6) circle (.075);
  \fill[llm!75,rounded corners=1.5pt] (-.6,-.14) rectangle (-.46,.16);\fill[llm!75,rounded corners=1.5pt] (.46,-.14) rectangle (.6,.16);
  \fill[llm,rounded corners=5pt] (-.5,-.42) rectangle (.5,.4);
  \fill[white,rounded corners=4pt] (-.39,-.31) rectangle (.39,.29);
  \foreach \x in {-.17,.17}{\fill[llm] (\x,.07) ellipse (.07 and .09);\fill[white] (\x+.025,.105) circle (.025);}
  \draw[llm,line width=1.2pt] (-.15,-.11) .. controls (-.08,-.22) and (.08,-.22) .. (.15,-.11);
}
\newcommand{\sysScene}{%
  \clip[rounded corners=3pt] (0,0) rectangle (3.49,2.35);
  \shade[top color=cyan!30!black!25!white,bottom color=cyan!8!white] (0,.8) rectangle (3.49,2.35);
  \fill[brown!50!gray!60] (0,.75) rectangle (.95,2.0);\fill[brown!35!gray!50] (2.75,.75) rectangle (3.49,2.0);
  \foreach \x/\y in {.15/1.05,.15/1.42,.55/1.05,.55/1.42}{\fill[blue!18!white] (\x,\y) rectangle +(.2,.2);}
  \foreach \x in {2.88,3.18}{\fill[blue!18!white] (\x,1.1) rectangle +(.17,.2);}
  \fill[black!55] (0,0) rectangle (3.49,.77);
  \foreach \x in {.1,.7,1.3,1.9,2.5,3.1}{\fill[white] (\x,.05)--(\x+.28,.05)--(\x+.24,.22)--(\x+.06,.22)--cycle;}
  \fill[red!65!black,rounded corners=1.5pt] (2.0,.5) rectangle (2.72,.76);\fill[red!65!black] (2.12,.74)--(2.21,.94)--(2.52,.94)--(2.6,.74)--cycle;
  \fill[black!88] (2.07,.43) rectangle (2.2,.53);\fill[black!88] (2.53,.43) rectangle (2.66,.53);
  \draw[yellow,line width=1.2pt,rounded corners=1.5pt] (1.93,.37) rectangle (2.79,1.01);
  \fill[ink] (1.42,.75) rectangle (1.48,1.2);
  \draw[white,fill=dev!85!black,line width=1pt,rounded corners=2pt] (.98,1.15) rectangle (1.92,1.57);
  \node[font=\fontfamily{phv}\bfseries\fontsize{8}{8}\selectfont,text=white] at (1.45,1.36) {CAF\'E};
}
\newcommand{\sysCard}[5]{\draw[box,#3!70,fill=white] (#1,.95) rectangle (#2,3.2);
  \path (#1,0) -- (#2,0) coordinate[midway] (m);
  \node[fb,anchor=base,align=center] at (m|-0,1.87) {#4};
  \node[lab,anchor=center] at (m|-0,1.4) {#5};}
\newcommand{\sysReturn}[5]{\draw[back,#3] (#1,.9)--(#1,.3)--(#2,.3)--(#2,.9);
  \path (#1,.3) -- (#2,.3) node[midway,lab,fill=white,inner xsep=4pt] {#4};
  \sysBadge{#2}{.3}{#3}{#5}}

\newcommand{\loopRepair}{\begin{tikzpicture}[sys]
  \useasboundingbox (0,-.55) rectangle (8.45,3.25);
  \sysCard{0}{2.35}{llm}{LLM planner}{``zoom in 4$\times$\\while walking''}
  \begin{scope}[shift={(1.175,2.58)},scale=.8]\sysRobot\end{scope}
  \sysCard{3.05}{5.4}{ink}{Validator}{walking limit:\\zoom at most 2$\times$}
  \node[big,text=ink] at (4.225,2.62) {\faShield*};
  \sysCard{6.1}{8.45}{dev}{Headset}{runs only plans\\that pass}
  \node[big,text=dev] at (7.275,2.62) {\faVrCardboard};
  \draw[flow,ink] (2.4,2.1)--(3.0,2.1);
  \draw[flow,good] (5.45,2.1)--(6.05,2.1);\node[f,text=good] at (5.72,2.36) {\faCheck};
  \sysReturn{3.9}{1.175}{bad}{\textcolor{bad}{fails: use 2$\times$}}{A}
  \draw[flow,gray2] (4.55,.9)--(4.55,-.1)--(7.275,-.1)--(7.275,.9);
  \node[lab,fill=white,inner xsep=4pt] at (5.95,-.1) {after two repairs:\\last valid plan};
\end{tikzpicture}}

\newcommand{\loopSituation}{\begin{tikzpicture}[sys]
  \useasboundingbox (0,.02) rectangle (8.45,3.25);
  \sysCard{0}{1.95}{dev}{Sensors}{light, place,\\movement, text}
  \node[big,text=dev] at (.975,2.62) {\faCamera};
  \sysCard{2.5}{4.45}{dev}{Situation check}{on the headset,\\no LLM call}
  \node[big,text=dev] at (3.475,2.62) {\faSearch};
  \foreach \y/\i/\t/\s in {2.52/\faBolt/switch the preset/known place or light,1.735/\faLightbulb/suggest them/one to three modules fit,.95/\faQuestionCircle/ask the wearer/more modules fit}{
    \draw[box,dev!70,fill=devL!50] (5.1,\y) rectangle (8.45,\y+.68);
    \node[ic,text=dev] at (5.42,\y+.34) {\i};
    \node[g,anchor=base west] at (5.75,\y+.41) {\s};\node[fb,anchor=base west] at (5.75,\y+.12) {\t};
    \draw[flow,dev] (4.5,2.07)--(4.76,2.07)--(4.76,\y+.34)--(5.05,\y+.34);}
  \draw[flow,dev] (2.0,2.07)--(2.45,2.07);
  \sysReturn{6.775}{.975}{dev}{the wearer moves on and the scene changes}{B}
\end{tikzpicture}}

\newcommand{\loopLearning}{\begin{tikzpicture}[sys]
  \useasboundingbox (0,.02) rectangle (8.45,3.25);
  \sysCard{0}{1.8}{who}{Wearer says}{``Too bright\\out here.''}
  \begin{scope}[shift={(.9,2.78)},scale=.62]\sysPerson\end{scope}
  \sysCard{2.1}{3.9}{llm}{LLM fixes it}{softens the\\view now}
  \begin{scope}[shift={(3.0,2.58)},scale=.8]\sysRobot\end{scope}
  \sysCard{4.2}{6.0}{dev}{Headset asks}{``Always do this\\in the sun?''}
  \node[big,text=dev] at (5.1,2.62) {\faQuestionCircle};
  \sysCard{6.65}{8.45}{amb}{Playbook}{new rule: if\\sunny, soften}
  \node[big,text=amb] at (7.55,2.62) {\faBookOpen};
  \draw[flow,ink] (1.84,2.07)--(2.07,2.07);\draw[flow,ink] (3.94,2.07)--(4.17,2.07);
  \draw[flow,good] (6.05,2.07)--(6.61,2.07);\node[f,text=good] at (6.32,2.32) {yes};
  \sysReturn{7.55}{.9}{who}{next sunny day, the view softens on its own}{D}
\end{tikzpicture}}

\newcommand{\loopBattery}{\begin{tikzpicture}[sys]
  \useasboundingbox (0,.02) rectangle (8.45,3.25);
  \sysCard{0}{1.5}{amb}{1\,h\,10 left}{always on\\the display}
  \node[big,text=amb] at (.75,2.62) {\faBatteryQuarter};
  \sysCard{1.8}{3.4}{who}{Wearer asks}{``Make it\\last longer.''}
  \begin{scope}[shift={(2.6,2.78)},scale=.62]\sysPerson\end{scope}
  \draw[box,llm!70,fill=white] (3.7,.95) rectangle (6.45,3.2);
  \begin{scope}[shift={(4.2,2.68)},scale=.6]\sysRobot\end{scope}
  \node[fb,anchor=west,align=left] at (4.66,2.7) {LLM lists\\the choices};
  \foreach \y/\i/\t/\s in {2.12/\faFont/text off/+25\,min,1.7/\faSearchPlus/zoom off/+10\,min}{
    \node[f,text=llm] at (3.98,\y) {\i};\node[f,anchor=base west] at (4.23,\y-.08) {\t};\node[fb,anchor=base east,text=good] at (6.33,\y-.08) {\s};}
  \node[f,text=bad] at (3.98,1.26) {\faLock};\node[f,anchor=base west] at (4.23,1.18) {hazards stay on};
  \sysCard{6.75}{8.45}{who}{Wearer picks}{text off}
  \node[big,text=who] at (7.6,2.62) {\faHandPointer};
  \draw[flow,ink] (1.54,2.07)--(1.77,2.07);\draw[flow,ink] (3.44,2.07)--(3.67,2.07);\draw[flow,ink] (6.49,2.07)--(6.72,2.07);
  \sysReturn{7.6}{.75}{amb}{plan is validated, new estimate: \textbf{1\,h\,35}}{C}
\end{tikzpicture}}
\usepackage{xspace}
\usepackage[capitalize,nameinlink]{cleveref}
\graphicspath{{figures/}{./}}
\newcommand{\frameworkName}{ModuLens\xspace}

\begin{document}

\title{On-the-go Personalization in Low-Vision AR Headsets with AI Agents}

\author{Hrishikesh Haritas and Meghna Rai}
\affiliation[obeypunctuation=true]{%
  \department{Language Technologies Institute},
  \department{School of Computer Science}\\
  \institution{Carnegie Mellon University}, \city{Pittsburgh}, \state{PA}, \country{USA}\\
  hharitas@andrew.cmu.edu, meghnara@andrew.cmu.edu}

\begin{abstract}
Augmented reality (AR) headsets have emerged as assistive tools for people with low vision (PLV) by rendering visual enhancements on their surroundings. We posit that \emph{dynamic personalization} is essential to truly harness their effectiveness. A person's assistive needs change across environments, and current systems do not automatically adapt their visual enhancements on the fly, with users resorting to cumbersome manual tuning. Further, the processing power of headsets varies, and the computational budget depends strongly on the user's current needs, the hardware, and the battery level. Existing work does not optimize the enhancement applied across these system constraints. Finally, several excellent situation-specific tools, such as kitchen aids, have been developed, but to benefit from them, users must know that each tool exists, install it as a separate application, and switch to it whenever the situation comes up. To remedy this, we present \frameworkName, a framework that uses a large language model (LLM) agent to select and configure enhancements for each environment. The framework uses a fast loop for latency-critical functions such as collision detection and a slow loop for heavier modules such as optical character recognition. Each enhancement is represented as a ``module'' with metadata describing its parameters, latency, and requirements. The LLM uses this metadata, the user's symptom profile, and the headset's computational limits to configure modules and assign them to the appropriate loops in each environment. It can also revise the pipeline in response to spoken feedback. Further, situation-specific tools can be implemented as a ``module'' in this framework, and the agent can invoke them whenever the user faces the corresponding situation. In a simulation with ten patients and everyday first-person video, presets fitted to each patient cut the time that the view was unusable from 49\% to 26\%, and switching presets with the situation cut it to 23\%. These presets were found by trying candidates in the simulator. Plans written directly by a small LLM left 42\% unusable, more than simple hand-written rules did (36\%).
\end{abstract}

\keywords{Low vision, augmented reality, accessibility, visual impairment simulation, AI agents}

\maketitle
\renewcommand{\shortauthors}{Hrishikesh Haritas and Meghna Rai}
\raggedbottom

\section{Introduction}

\begin{figure}[t]
  \centering
  \includegraphics[width=\columnwidth]{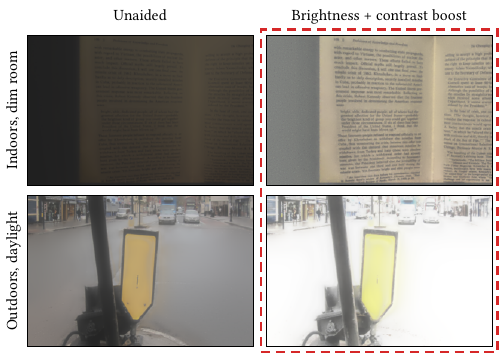}
  \Description{A two-by-two grid of simulated views for a person with dense cataracts. Top row, a book page in a dim room: unaided, the page is dark and the print is barely visible; with a brightness and contrast boost, the page is bright and the print is legible. Bottom row, a street crossing in daylight: unaided, the view is hazy but the cars and the crossing post are visible; with the same boost, the road and buildings turn almost white and the distant cars fade into the background.}
  \caption{Simulated vision of a patient with heavy cataracts. The enhancements applied indoors (first row) exacerbate visual problems when applied outside (second row). The views come from an earlier version of our simulator. Photos: TextVQA~\cite{Singh2019TextVQA} and COCO~\cite{Lin2014COCO}.}
  \label{fig:teaser}
\end{figure}

People with Low Vision (PLV) experience visual impairments that cannot be fully corrected with spectacles, medication, or surgery. Globally, age-related macular degeneration, glaucoma and diabetic retinopathy caused moderate or severe vision impairment in over 13 million adults aged 50 and older in 2020~\cite{GBD2021Causes}. Most PLV retain some functional vision~\cite{Varma2016}, and augmented reality (AR) headsets have emerged as popular assistive devices~\cite{Deemer2018,Stearns2018,Kinateder2018,Lee2024CookAR,Wu2026SceneGlance}.
Such headsets popularly support a ``passthrough'' feature, where a user can view their surroundings in the headset through cameras~\cite{Apple2023VisionPro,Meta2023Quest3}. 
PLV solutions post-process this camera feed by applying magnification, contrast enhancement, edge highlighting, and other techniques that have shown benefits in research studies and commercial devices~\cite{Massof1992,Deemer2018,Zhao2015ForeSee,VargasMartin2002,eSight2023patent,Eyedaptic2024patent}. Growing computational power, wider social acceptance, and falling costs have boosted the use of AR headsets as everyday assistive technology~\cite{Apple2023VisionPro,Meta2023Quest3}.

With several enhancements to choose from and adjust, PLV may need guidance when configuring their headsets, and today this guidance comes from people. For example, eSight pairs each eSight Go user with a coach who has low vision and uses the device daily. The coach helps set up the headset, explains its controls, and answers questions such as which settings to use for watching television or going outdoors~\cite{eSightCoaches,eSightFAQ}. However, coaching takes place in a small number of video sessions~\cite{eSightFAQ}, while the right settings keep changing with the environment, battery level, network availability, user intent and many other factors. We envision a personal coach built into the headset itself, one that knows the wearer's symptoms, remembers what has worked for them, and adapts the settings as tasks and surroundings change throughout the day. Such a coach would complement human coaches and clinicians, who cannot be present each time the settings need to change.

Thus, we argue that effective visual assistance requires \emph{dynamic personalization}, i.e., automatically adapting assistive enhancements on the fly when these headsets are used in the wild. An enhancement that improves visibility in one context can be harmful in another, particularly for people with low vision who are sensitive to glare. As \cref{fig:teaser} illustrates, the same increase in brightness and contrast that makes the print legible in a dim room can wash out the road in bright sunlight, making approaching vehicles harder to detect. The appropriate settings depend on the wearer's remaining vision, task and surroundings~\cite{Zhao2015ForeSee}. While patents from device makers describe saved presets, automatic switching based on ambient light~\cite{eSight2023patent} and settings learned from the wearer's own adjustments~\cite{Eyedaptic2024patent}, these only capture some of the possible variance. In a week-long diary study, 10 of 12 participants with low vision adjusted their AR navigation aids as the brightness of the scene changed, and participants found frequent manual adjustment burdensome~\cite{Wu2026NavSight}. A headset must therefore recognize when to modify or disable an enhancement as the wearer's needs change.

Further, optimizing assistive applications on AR headsets requires assessing the benefits of each visual enhancement against their computational costs. Headsets differ in processing power and memory capacity, and the vision models that support these enhancements compete for CPU time, RAM and energy. The computational cost of each enhancement also varies with system parameters such as battery level, network strength, and power mode. More crucially, the benefit of each enhancement depends on the user's intent, symptoms, and environment, among other factors. Thus, \emph{dynamic personalization} is essential for human-aware system design for assistive applications.

Researchers have developed a range of AR applications to help PLV perform specific everyday tasks. For instance, CookAR highlights where to grasp kitchen utensils~\cite{Lee2024CookAR}, CueSee guides users toward a target product on a crowded shelf~\cite{Zhao2016CueSee}, and Chroma helps users distinguish colors~\cite{Tanuwidjaja2014}. Users may be unaware that an application suited to their task exists~\cite{Senjam2021}, or may not put in the effort to install and learn it for a task they perform only occasionally, provided the application even supports their headset's hardware and software. Even when installed, they must still switch to it each time the need arises. In the NavSight field study, for example, one participant switched from the navigation aid to a separate pedestrian-signal application at every crossing~\cite{Wu2026NavSight}. We propose implementing these capabilities as task-specific modules within a common framework. By modeling the wearer's intent, the system could identify when a module would be useful and suggest activating it alongside the wearer's existing enhancements. Such modularity is a natural consequence of \emph{dynamic personalization}.

This modularity also allows us to adapt features of non-AR applications for PLV. Applications like ZoomText magnify screen content and adjust its contrast~\cite{FreedomScientificZoomText}, while Audio Trace in the Desmos Graphing Calculator lets users hear the shape of a curve~\cite{DesmosAudioTrace}. We believe these enhancements are best applied \textit{on the user's side}, as modules of an assistive AR headset, supported by recent advances in the visual perception of LLMs and OCR models. The headset could invoke the appropriate module for each task without requiring users to install and launch separate assistive tools. Because these modules would operate directly on the displayed content, PLV could use the same applications as their peers even when those applications are incompatible with their preferred assistive tools.  

Additionally, with \emph{dynamic personalization}, a headset could provide hybrid solutions combining visual enhancement and sensory substitution in situations where the user's eyesight completely fails them. The balance between visual and auditory signals could also shift over time in response to worsening vision~\cite{NEIGlaucomaVision}.

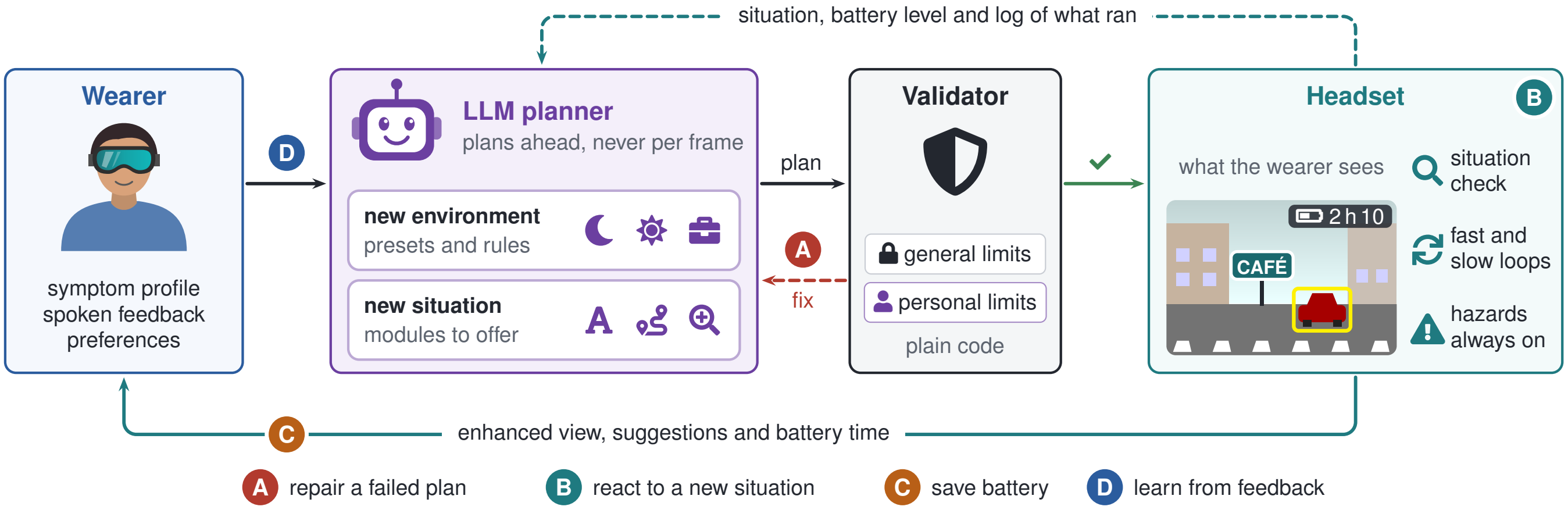
\begin{figure*}[t]
  \centering
  \resizebox{\textwidth}{!}{\begin{tikzpicture}[sys]
  \useasboundingbox (0,-.6) rectangle (17.7,5.35);
  \draw[box,who,fill=whoL!30] (0,.95) rectangle (2.7,4.4);
  \node[ttl,text=who] at (1.35,4.1) {Wearer};
  \begin{scope}[shift={(1.35,3.3)},scale=1.05]\sysPerson\end{scope}
  \node[lab] at (1.35,1.6) {symptom profile\\spoken feedback\\preferences};
  \draw[box,llm,fill=llmL!70] (3.7,.95) rectangle (8.55,4.4);
  \begin{scope}[shift={(4.45,3.72)},scale=.85]\sysRobot\end{scope}
  \node[ttl,text=llm,anchor=west] at (5.2,3.9) {LLM planner};
  \node[g,anchor=west] at (5.2,3.55) {plans ahead, never per frame};
  \foreach \y/\t/\s/\a/\b/\c in {2.12/new environment/presets and rules/\faMoon/\faSun/\faBriefcase,1.1/new situation/modules to offer/\faFont/\faRoute/\faSearchPlus}{
    \draw[box,llm!45,fill=white] (3.9,\y) rectangle (8.35,\y+.9);
    \node[fb,anchor=base west] at (4.08,\y+.53) {\t};\node[g,anchor=base west] at (4.08,\y+.2) {\s};
    \node[ic,text=llm] at (6.75,\y+.45) {\a};\node[ic,text=llm] at (7.35,\y+.45) {\b};\node[ic,text=llm] at (7.95,\y+.45) {\c};}
  \draw[box,ink,fill=pale] (9.6,.95) rectangle (12.0,4.4);
  \node[ttl] at (10.8,4.1) {Validator};
  \node[font=\fontsize{22}{22}\selectfont,text=ink] at (10.8,3.35) {\faShield*};
  \node[chip,draw=line,fill=white,minimum width=2.05cm] at (10.8,2.3) {\faLock~~general limits};
  \node[chip,draw=llm!60,fill=white,minimum width=2.05cm] at (10.8,1.75) {\textcolor{llm}{\faUser}~~personal limits};
  \node[g] at (10.8,1.24) {plain code};
  \draw[box,dev,fill=devL!30] (13.0,.95) rectangle (17.7,4.4);
  \node[ttl,text=dev] at (15.35,4.1) {Headset};
  \begin{scope}[shift={(13.2,1.15)},scale=.75]
    \begin{scope}[transform shape]\sysScene\end{scope}
    \fill[ink,opacity=.85,rounded corners=2pt] (1.85,1.93) rectangle (3.42,2.28);
    \node[f,text=white] at (2.635,2.105) {\faBatteryHalf~~2\,h\,10};
  \end{scope}
  \node[g] at (14.51,3.3) {what the wearer sees};
  \foreach \y/\i/\t/\k in {3.25/\faSearch/situation/check,2.35/\faSync/fast and/slow loops,1.45/\faExclamationTriangle/hazards/always on}{
    \node[ic,text=dev] at (16.17,\y) {\i};\node[f,anchor=west,align=left] at (16.43,\y) {\t\\\k};}
  \draw[flow,ink] (2.75,3.1)--(3.65,3.1);
  \draw[flow,ink] (8.6,3.1)--(9.55,3.1);\node[f] at (9.05,3.32) {plan};
  \draw[flow,good] (12.05,3.1)--(12.95,3.1);\node[f,text=good] at (12.45,3.35) {\faCheck};
  \draw[back,bad] (9.55,2.0)--(8.6,2.0);\node[f,text=bad] at (9.07,1.78) {fix};
  \draw[flow,dev] (15.35,.9)--(15.35,.25)--(1.35,.25)--(1.35,.9);
  \node[f,fill=white,inner xsep=5pt] at (7.6,.25) {enhanced view, suggestions and battery time};
  \draw[back,dev] (15.35,4.45)--(15.35,5.0)--(6.1,5.0)--(6.1,4.45);
  \node[f,fill=white,inner xsep=5pt] at (10.6,5.0) {situation, battery level and log of what ran};
  \sysBadge{9.07}{2.35}{bad}{A}\sysBadge{17.38}{4.08}{dev}{B}\sysBadge{3.2}{3.45}{who}{D}\sysBadge{3.2}{.25}{amb}{C}
  \foreach \x/\c/\l/\t in {2.9/bad/A/repair a failed plan,6.35/dev/B/react to a new situation,10.2/amb/C/save battery,12.5/who/D/learn from feedback}{
    \sysBadge{\x}{-.35}{\c}{\l}\node[f,anchor=base west] at (\x+.33,-.44) {\t};}
\end{tikzpicture}}
  \Description{System diagram read from left to right. The wearer provides a symptom profile, spoken feedback and preferences to the LLM planner. The planner prepares presets and rules for new environments and modules to offer in new situations. The validator checks each plan against general and personal limits and returns failed plans to the planner. The headset runs the plans that pass, with a situation check, fast and slow loops and hazard warnings that are always on. The enhanced view, suggestions and battery time return to the wearer, and the situation, battery level and a log return to the planner. Letters A to D mark the feedback loops.}
  \caption{\frameworkName{} at a glance. An LLM plans ahead, a validator checks every plan, and the headset runs only the plans that pass. Feedback loops, each shown in its own figure, keep the view suited to the wearer: (A)~repairing a failed plan (\cref{fig:loop-repair}), (B)~reacting to a new situation (\cref{fig:loop-situation}), (C)~saving battery (\cref{fig:loop-battery}), and (D)~learning from feedback (\cref{fig:loop-learning}).}
  \label{fig:overview}
\end{figure*}

We present \frameworkName{}, a framework for dynamically personalizing visual enhancements on AR headsets (\cref{fig:overview}). Specifically, we make the following contributions.
\begin{enumerate}
\item \frameworkName{}, which uses an agentic planner to dynamically personalize visual enhancements based on the wearer's symptoms, the surrounding environment, and the headset's current state.
\item A two-tier guardrail design, in which a deterministic validator checks every plan against general limits for all wearers and tighter limits for the individual, so that no plan reaches the display unchecked.
\item A Model Context Protocol (MCP) server that offers 21 enhancement modules to an agent, including simplified versions of published tools such as CookAR~\cite{Lee2024CookAR} and CueSee~\cite{Zhao2016CueSee}.
\item A simulation-based evaluation of \frameworkName{} with simulated patients. Fitting the settings to the patient helped most, and switching them with the situation added a smaller gain. The plans of the small LLM that we tested did not improve on hand-written rules.
\item The framework, simulator, simulated patients and result logs, to be released as open source with the final version.
\end{enumerate}
We leave a full evaluation with people with low vision to future work.

\section{Related Work}

PLV adjust their visual enhancements as their tasks and surroundings change. Zhao et al.\ found that most participants combined several enhancements and that their preferred combinations varied by task~\cite{Zhao2015ForeSee,Zhao2019TACCESS}. SeeingVR offers similar flexibility in VR, allowing PLV to combine 14 accessibility tools~\cite{Zhao2019SeeingVR}. In the NavSight field study, participants adjusted their navigation aids as brightness changed with the weather and the time of day, and found frequent manual adjustment burdensome~\cite{Wu2026NavSight}. To reduce this burden, a headset must recognize when the wearer is likely to need an adjustment.

Many PLV already use phones and tablets as visual aids. In one interview study, 14 of 32 participants reported doing so, and they valued being able to vary the magnification and to use the device on the go~\cite{Golubova2021}. Applications such as Seeing AI and Be My Eyes read text or describe a scene, but the user must first point the camera at the right target, and some users with visual impairments find this difficult~\cite{Kim2022AssistiveApps}. A headset avoids part of this effort because its camera already follows the wearer's head, and it can keep an enhancement in view while the wearer moves. The remaining difficulty is deciding which enhancement to show, which is the problem we address.

Outside low-vision applications, AR systems use the wearer's activity and surroundings to determine how much information to display and where to place it~\cite{Grubert2017,Davari2024iAR}. Lindlbauer et al.\ assign a cognitive cost to each level of detail an application can display~\cite{Lindlbauer2019}. As the wearer's task demands more attention, their optimizer reduces the level of detail or hides less relevant applications. SituationAdapt detects nearby people and objects, then uses a vision--language model to assess which parts of the scene should remain unobstructed~\cite{Li2024SituationAdapt}. Its optimizer uses these assessments to position interface elements. Both systems adapt the interface by estimating what the wearer needs to attend to.

For PLV, the same contextual cues can guide the choice of visual enhancements. An eSight patent describes switching between modes based on ambient light and on what the camera detects~\cite{eSight2023patent}. An Eyedaptic patent describes learning a wearer's preferences from manual adjustments and restoring those settings when similar conditions recur~\cite{Eyedaptic2024patent}. These approaches can anticipate familiar adjustments, but a change in user intent may be difficult to infer from the scene alone.

Natural language allows wearers to communicate their intent directly. ProgramAT uses a coding agent to build camera-based assistive applications from a user's description of a task~\cite{Seehorn2026Bespoke}. ShadAR translates spoken requests into pixel shaders that modify selected regions of the AR passthrough feed~\cite{Mei2026ShadAR}. Eyedaptic reports that Eva, its AI agent for the EYE7 glasses, can adjust the display when a wearer reports difficulty reading~\cite{Eyedaptic2026Eva}. A related patent application describes how an AI assistant can use the wearer's activity, surroundings, and learned preferences to select those settings~\cite{Cormier2026Eyedaptic}. Eva is the closest system to ours because it lets the wearer describe the problem and leaves the choice of enhancement to the agent. Unlike Eva, \frameworkName{} also weighs each enhancement against the headset's available resources and can bring in task-specific modules from other developers.

Other work personalizes an interface to one person. SUPPLE generates interfaces suited to a user's motor abilities~\cite{Gajos2008Supple}, and Meta-PO uses the choices of earlier users to find a new user's preferred visual appearance more quickly~\cite{Li2025MetaPO}. AutoOptimization uses several LLM agents to turn a user's instructions into an optimized layout of mixed reality widgets~\cite{Li2026AutoOptimization}. These systems find good settings for a given interface. We are concerned with how such settings should change as the wearer moves between environments and tasks. Task-specific AR aids, such as VisiMark for indoor landmarks~\cite{Chen2025VisiMark}, are the kind of tool that our framework would bring in as a module.

To the best of our knowledge, \frameworkName{} is the first framework for low-vision AR headsets in which an AI agent dynamically personalizes enhancements across applications through a common MCP interface. The agent selects and combines modules based on the wearer's symptoms and intent, the environment, and the headset's available resources.

\section{System Design}
\label{sec:system}

\frameworkName{} adapts the display of an AR headset to its wearer's symptoms, the activity they are performing and their environment, and keeps adapting as these factors change throughout the day. The following subsections describe the working of the system in detail. We cover how it represents the wearer (\cref{sec:inputs}) and the available enhancements (\cref{sec:modules}), how it plans across environments and situations (\cref{sec:planning}), and how it keeps those plans safe (\cref{sec:validator}). Next, we explain how the headset runs the plans (\cref{sec:executor}), manages the battery (\cref{sec:battery}) and learns from the wearer (\cref{sec:feedback}). We end this section with how each part can be swapped out (\cref{sec:flexibility}) and what our prototype implements (\cref{sec:prototype}).

\subsection{Overview}
\label{sec:sysoverview}
\frameworkName{} operates an AI agent, powered by an LLM planner, between the headset and its wearer. This planner uses a wearer's preferences and symptoms to choose settings suited to them. It then determines settings for different locations ahead of time and provides the wearer with different tools depending on their current task.

We refer to each enhancement as a \emph{module}, which can range from a text reader to a contrast filter. Modules state when they should be used, what resources they require, and what they cost. The planner uses this information to determine which enhancements can be used within the current limits of processing and battery life.

\begin{figure}[t]
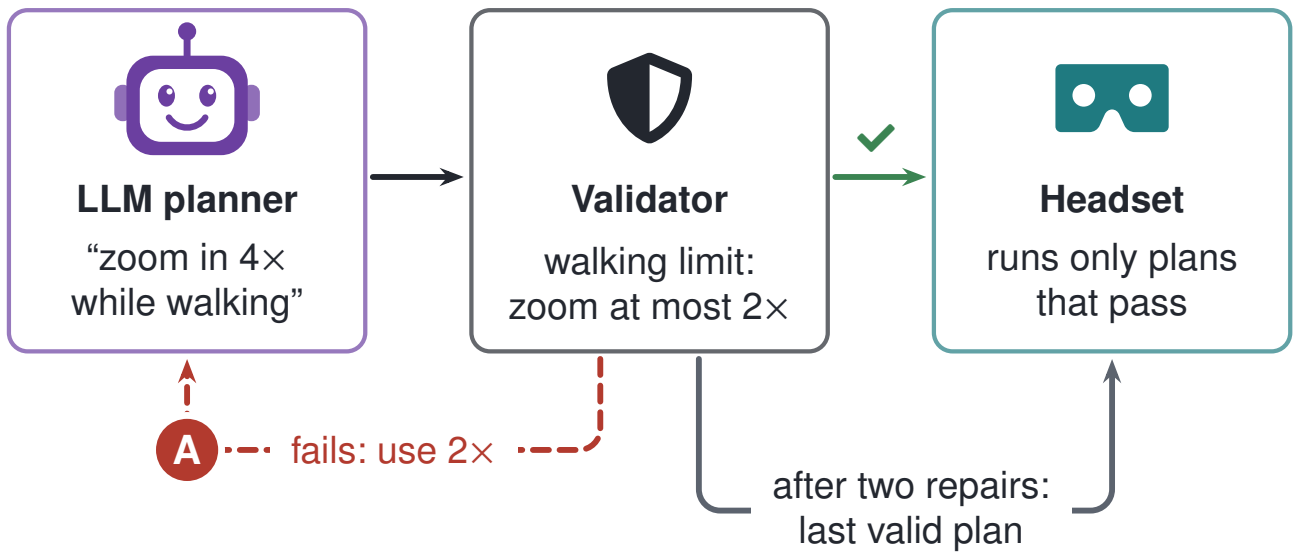

  \centering
  \resizebox{\linewidth}{!}{\loopRepair}
  \Description{Loop A. The planner proposes zooming in four times while walking. The validator, whose walking limit is two times, returns the plan with the fix. Plans that pass run on the headset. After two failed repairs the headset uses the last valid plan.}
  \caption{Loop A, repair. A plan that breaks a limit goes back to the LLM together with the change that would fix it. Only plans that pass reach the headset.}
  \label{fig:loop-repair}
\end{figure}

\begin{figure}[t]
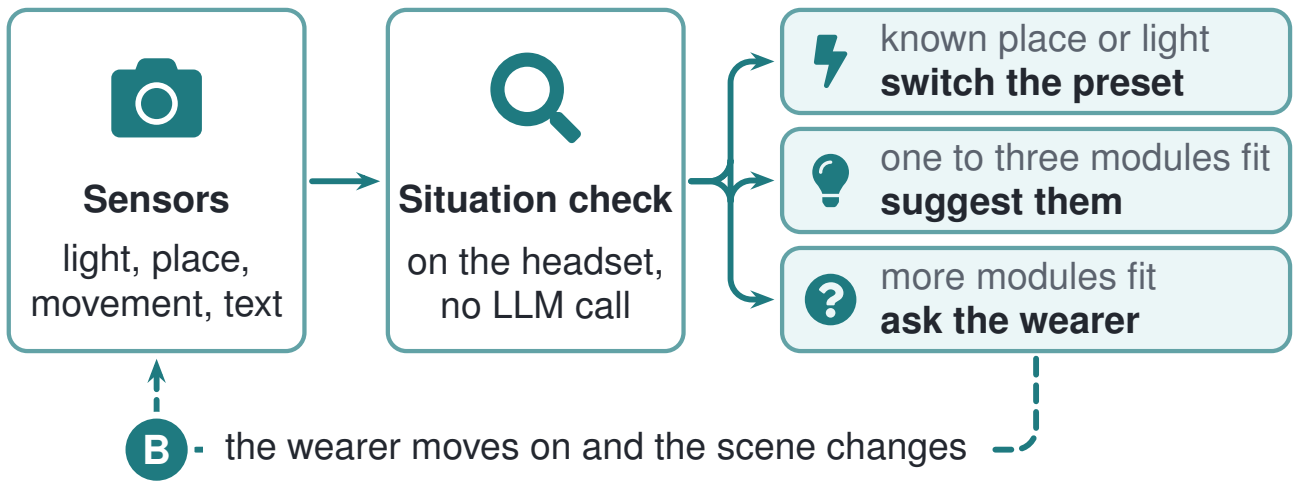

  \centering
  \resizebox{\linewidth}{!}{\loopSituation}
  \Description{Loop B. Sensors for light, place, movement and text feed a situation check on the headset. A known place or light switches the preset, one to three matching modules are suggested, and with more matches the headset asks the wearer. The loop repeats when the scene changes.}
  \caption{Loop B, situation check. The headset adapts to each new scene without waiting for the LLM. Presets switch on their own, while modules start only if the wearer accepts them.}
  \label{fig:loop-situation}
\end{figure}

\begin{figure}[t]
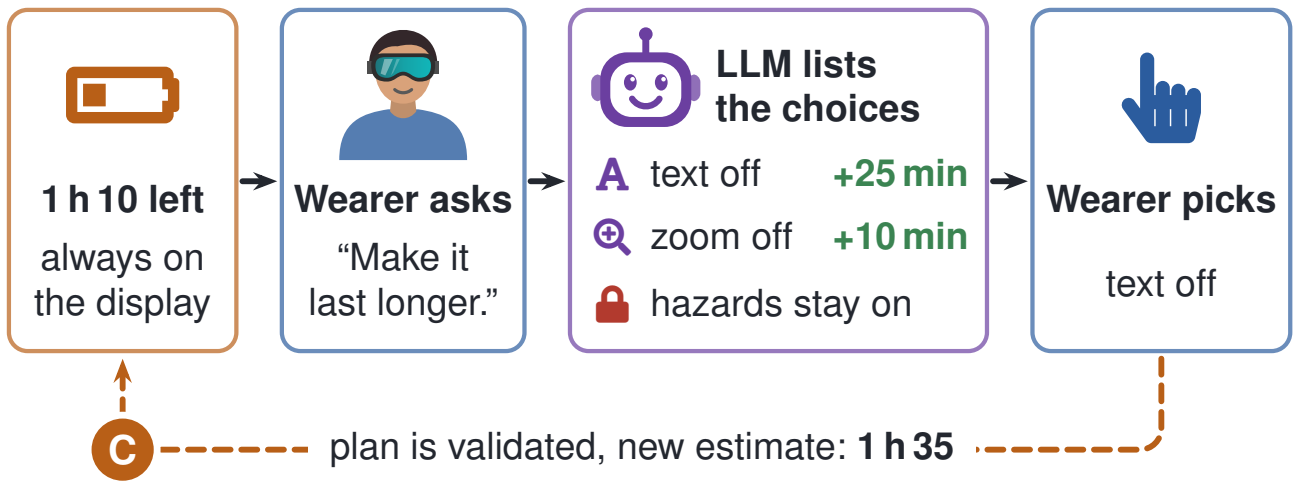

  \centering
  \resizebox{\linewidth}{!}{\loopBattery}
  \Description{Loop C. The display shows 1 hour 10 minutes left. The wearer asks to make it last longer. The LLM lists choices: text off gains 25 minutes, zoom off gains 10 minutes, and hazard warnings stay on. The wearer picks text off, the plan is validated, and the new estimate is 1 hour 35 minutes.}
  \caption{Loop C, battery. The LLM lists what each module costs, and the wearer decides what to give up. Hazard warnings are never on the list. Times are illustrative.}
  \label{fig:loop-battery}
\end{figure}

\begin{figure}[t]
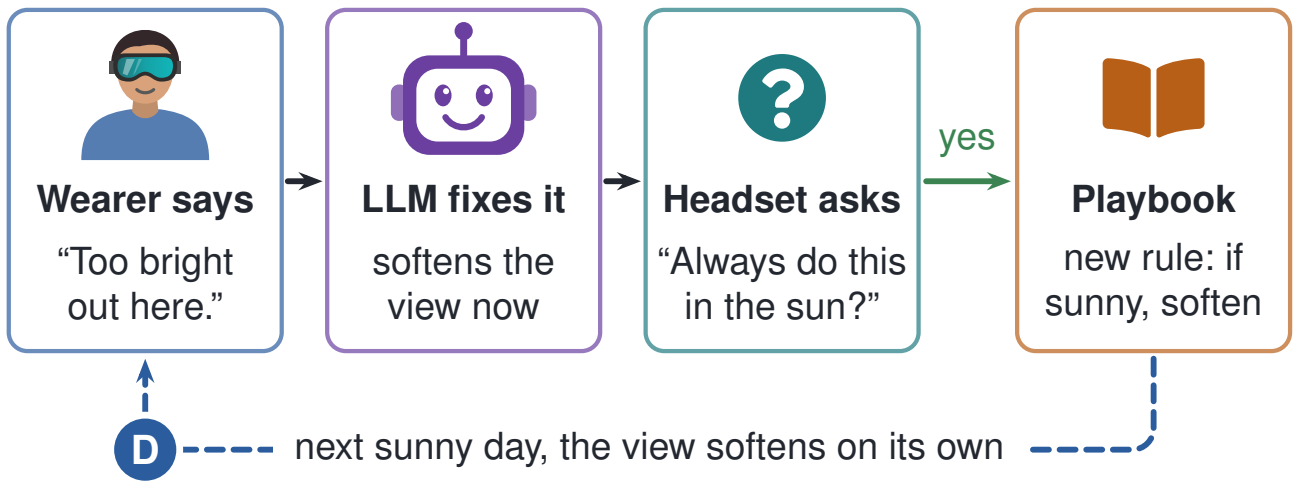

  \centering
  \resizebox{\linewidth}{!}{\loopLearning}
  \Description{Loop D. The wearer says it is too bright. The LLM softens the view now. The headset asks whether to always do this in the sun. After a yes, the playbook stores a rule, and on the next sunny day the view softens on its own.}
  \caption{Loop D, learning from feedback. One complaint fixes the view now and, if the wearer agrees, becomes a rule that applies the next time.}
  \label{fig:loop-learning}
\end{figure}

For example, the wearer in \cref{fig:teaser} has cataracts, making them sensitive to glare. While contrast enhancement may be useful in a dim room to read, it would render a sunny street too bright. The planner, upon reading the wearer profile, writes a \emph{playbook} to raise contrast in dim areas and reduce glare in bright areas. Plans are checked against safety limits by a validator. Failed plans are sent back to the planner (\cref{fig:loop-repair}). Plans that pass are saved to the headset to be used without needing the planner. Upon going outside, the headset will detect the change in brightness and switch to the street settings automatically. If the wearer stops to read a menu, the headset will offer to read it (\cref{fig:loop-situation}). Wearers can choose to extend battery life by selecting features to turn off (\cref{fig:loop-battery}). The wearer can also tell the system to adjust brightness, and if they agree, the planner can save this change for future use (\cref{fig:loop-learning}).

Because planning can take several seconds, the system works in the background to plan and update plans as needed. Already approved plans are executed by the headset without waiting on the planner.

\subsection{User Model}
\label{sec:inputs}
The user model contains what a low-vision coach would want to know about the wearer. Its core is a \emph{symptom profile}, which includes the diagnosis, a history of the wearer's vision, best-corrected acuity (logMAR), Pelli--Robson contrast sensitivity~\cite{PelliRobson1988}, visual field, glare sensitivity, night blindness, color vision and any other visual problems they might have. It also includes wearer preferences and limits that the system learns over time. The system only learns from that specific wearer.

For the initial setup we assume the wearer has set up the headset with a clinician or coach~\cite{eSightCoaches}. We do not include that here, since we assume that is done beforehand, as it is much easier to set up the headset manually with a clinician than to do it with an LLM. Our work starts once the wearer is done with the initial setup and starts moving from place to place.

Prior work has determined where the content is placed on the screen depending on what the wearer is doing~\cite{Davari2024iAR,Li2024SituationAdapt}, and we do the same. This can also include scaling down the content to fit into a small area of the screen~\cite{VargasMartin2002}. Standard perimetry is used to find the area on the screen with visual loss of less than 10\,dB, called the \emph{seeing field}. Inside it are a few named regions, called \emph{placement anchors}, where the planner can place a panel or magnifier (\cref{fig:fields}). The challenge is deciding which panel to place in which anchor, as the wearer's needs change based on what the wearer is doing. A panel that is useful when working at a desk can be obstructive when walking on the street. Therefore we use a playbook, described in \cref{sec:environments}, to decide which panel to place in which anchor based on the wearer's situation. This makes the playbook a temporal version of these static solutions.

\subsection{Enhancement Modules}
\label{sec:modules}
Modules process camera frames, and our registry currently holds 21 modules, listed in \cref{tab:blocks}. Examples of modules that process camera frames in full view are: equalizing contrast~\cite{Zuiderveld1994}, reducing glare, or recoloring images for color vision deficiency~\cite{Machado2009}. Some modules add a second view, such as a minified full view or a magnified view. Modules may draw highlights on top of the view, such as edges~\cite{Canny1986}, faces~\cite{Viola2001}, pointers to things outside the wearer's seeing field, hazards~\cite{Ge2021YOLOX}, and a text box that contains a larger version of text within the scene~\cite{RapidOCR}. Modules may also perform a single task, such as flattening a sheet of paper to make the text on it easier to read, as would a page reader, or displaying a bar chart with larger labels. Other examples are the kitchen module that draws highlights on hot and sharp things as does CookAR~\cite{Lee2024CookAR} and the object finder that highlights a specific item as CueSee does~\cite{Zhao2016CueSee}. These modules perform tasks that are already known. However, our implementation of an agent that may select modules, combine modules, and schedule modules is novel.

\begin{table}[t]
\centering
\caption{Enhancement modules in the registry: timing class, whether the output is placed, and measured cost per 1200$\times$800 frame in ms on four cores of a cloud CPU and of a laptop (Apple M2, in a container without a GPU). Two values are the light and full versions. For async and on-demand modules the cost is the analysis in the slow loop; drawing its result takes under 3\,ms. With only two laptop cores, the light \texttt{text\_rerender} and \texttt{rsvp\_reader} take over 300\,ms and exceed the 250\,ms limit for async modules, so the validator would reject them there. The modules below the line are not part of the evaluation.}
\label{tab:blocks}
\footnotesize
\setlength{\tabcolsep}{3.5pt}
\begin{tabular}{@{}lllrr@{}}
\toprule
Module & Timing & Output & Cloud & Laptop \\
\midrule
\texttt{brightness\_gamma} & sync & full & 0.4 & 0.1 \\
\texttt{clahe\_contrast} & sync & full & 7.1 & 2.9 \\
\texttt{edge\_overlay} & sync & full & 6.3 & 3.5 \\
\texttt{magnifier\_window} & sync & placed & 0.4 & 0.1 \\
\texttt{minify\_to\_field} & sync & placed & 2.1 & 2.4 \\
\texttt{peripheral\_cue\_relocation} & sync & placed & 1.1 & 0.5 \\
\texttt{daltonize\_recolor} & sync & full & 0.6 & 0.6 \\
\texttt{glare\_suppression} & sync & full & 0.3 & 0.1 \\
\texttt{low\_light\_enhance} & sync & full & 1.5 & 0.7 \\
\texttt{invert\_polarity} & sync & full & 4.1 & 1.6 \\
\texttt{face\_highlight} & async & full & 31 & 18 \\
\texttt{text\_rerender} & async / on-demand & placed & 163 / 507 & 102 / 421 \\
\texttt{hazard\_highlight} & async & placed & 13 / 33 & 13 / 50 \\
\midrule
\texttt{rsvp\_reader} & async / on-demand & placed & 165 / 509 & 104 / 421 \\
\texttt{page\_reader} & async / on-demand & placed & 14 / 506 & 7.1 / 453 \\
\texttt{kitchen\_aid} & async & full & 12 / 110 & 14 / 179 \\
\texttt{chart\_reader} & on-demand & placed & 424 & 341 \\
\texttt{object\_finder} & async & placed & 12 / 108 & 13 / 171 \\
\texttt{color\_identifier} & sync & placed & 0.6 & 0.2 \\
\texttt{line\_guide} & sync & full & 0.6 & 0.4 \\
\texttt{color\_tint} & sync & full & 2.1 & 3.7 \\
\bottomrule
\end{tabular}
\end{table}

Each module has a \emph{manifest} that can be used by both the planner and the validator. It declares:
\begin{itemize}
\item \emph{Invocation trigger:} in plain language, when the module is useful, e.g., ``the wearer is trying to read printed text''.
\item \emph{System cost:} how long it takes to process the image and how much power it consumes.
\item \emph{Interactions:} modules it conflicts with or works well with.
\item \emph{Parameters:} things about the module that the planner may adjust, within allowed ranges.
\item \emph{Default loop:} if the module runs for each image (\emph{sync}), may run a few images behind (\emph{async}), or may run when the wearer requests (\emph{on-demand}).
\item \emph{Placement:} if the module outputs must fall inside the wearer's seeing field.
\end{itemize}

Heavier modules can have a light version that may run on the headset, and a full version running on a cloud server. For example, hazard detection light takes 13\,ms and full takes 33\,ms on a cloud CPU.

ShadAR uses an LLM to produce code for a custom shader based on the wearer's request~\cite{Mei2026ShadAR}. Our system composes predefined modules, whose behavior and cost are known in advance. To add a new module, its manifest can be loaded into our system without retraining the model or changing the validator. This opens a path for research prototypes, such as CookAR and CueSee, to be tested on the wearers they are intended for.

\subsection{Planning for Persistent Assistance}
\label{sec:planning}
Given the symptom profile $p$, situational context $s$, and module registry, the planner constructs a processing pipeline as follows:
\begin{equation}
\pi = \langle (m_1,\theta_1,r_1,\ell_1), \ldots, (m_k,\theta_k,r_k,\ell_k) \rangle.
\label{eq:pipeline}
\end{equation}
In this representation, $m_i$ is the module, $\theta_i$ represents its parameters, $r_i$ its region if any, and $\ell_i$ the processing loop in which it is executed. Each module starts in the default loop set in its manifest, and the planner adjusts loop execution based on the situational context, for example, reducing the frequency of the text reader module to conserve power on low battery. Situational context is defined by factors such as task description, ambient light, motion, network availability, and battery status of the wearer's device, as well as the active on-device detectors. For local models, output formats are constrained to the pipeline's predefined output schema~\cite{Willard2023Outlines}.

A single pipeline is situation-specific, but the system must continuously assist the wearer. There are two types of situational change. First, environmental changes do not change the wearer's overall visual goal. The system therefore modifies the display automatically to best represent the wearer's original goal in the new environment. Second, when the wearer changes their activity, they may have a new goal, in which case the headset presents options to the wearer.

\subsubsection{Persistence across environments}
\label{sec:environments}
Settings to make a dim hallway legible may result in an overly bright display on a sunny street, requiring the wearer to continuously manually adjust the display settings~\cite{Wu2026NavSight}. The planner creates a personal \emph{playbook} to accommodate these changes. Entries in the playbook link various combinations of situation criteria (lighting, location, movement, and battery level) to specific system responses. Responses may be either a \emph{preset} or a \emph{rule}. Presets define full pipelines for particular situations, for example, a ``work'' preset might contain settings for text reading and OCR to display text at a comfortable visual level for desk work, with the text panel placed where it suits someone at a desk. Rules are used to make localized adjustments to the current active pipeline, such as adjusting the gain level for direct sunlight, raising an object detector's threshold (never the hazard detector's), or drawing fewer edges when the scene is busy. Rules are written by the planner for a wearer and modified based on the wearer's updated preferences.

Patents for commercially available products describe switching between presets depending on the level of ambient light, and restoring presets manually adjusted by the wearer when that light condition is again encountered~\cite{eSight2023patent,Eyedaptic2024patent}. In our approach, entries in the playbook contain not only visual adjustments but also module placements and settings, which are generated in advance based on the wearer's profile and modified following the wearer's input.

\subsubsection{Persistence across situations}
\label{sec:situations}
A module is of no use if the wearer is unaware of its existence. Thus the headset uses the invocation trigger for each module to determine its applicability. When a module is added to the system, its plain language invocation trigger is mapped by the planner to a set of conditions based on the inputs available on the headset. The text panel module's trigger, for instance, can become the condition ``text is detected near the center of the view while the head is still''. Similarly, the accessible plots module can be offered when a wearer is focusing on a chart. This frees module developers from having to understand headset specific hardware, and allows the headset to evaluate triggers without use of the LLM.

If a small number of modules match, the HUD displays them, and can read them to the wearer on request. Since more modules would be difficult for someone with low vision to read on the HUD, the headset would instead ask what the wearer would like to do. The wearer can respond either by speaking what they want to do or asking the LLM to help them decide. No module can be started without the wearer's consent. Wearers can select modules to be included in a preset.

\subsection{Two-Tier Guardrails}
\label{sec:validator}
A plan can be well formed but still be unsafe. For example, a magnifier can be too strong to use when walking, or a panel can cover the only part of the field where the wearer can see. A \emph{validator}, written as deterministic code that the LLM cannot modify, is used to check every pipeline before use. This is in accordance with the LLM-Modulo framework, which pairs an LLM with outside verifiers~\cite{Kambhampati2024LLMModulo}, and the concept of shielding learned agents from unsafe actions~\cite{Alshiekh2018Shielding}. There are two levels of limits in the validator.

\paragraph{General limits.} General limits apply to all wearers (\cref{tab:constraints}). The thresholds, such as 80\% visibility, 40\% coverage and 2$\times$ magnification, are design choices and are not based on clinical standards.

\begin{table}[t]
\caption{General limits enforced by the validator. $V$ is the seeing field and $r_i$ the region of module $m_i$.}
\label{tab:constraints}
\small
\begin{tabular}{@{}p{.17\linewidth}p{.77\linewidth}@{}}
\toprule
\textbf{Group} & \textbf{Constraint} \\
\midrule
Schema & Modules are registered and appear once; parameters, targets and triggers are allowed; regions and anchors are valid \\
\addlinespace
Visibility & $|r_i\cap V|/|r_i|\ge 0.8$ for every module with essential output \\
\addlinespace
Latency & Sync modules take at most 33.3\,ms in total; each async module at most 250\,ms; each on-demand module at most 2\,s \\
\addlinespace
Safety & While walking: magnification at most 2$\times$, essential overlays over at most 40\% of $V$, no inversion, and a hazard, cue or minification module for wearers with field loss. Always: parameters within clinician bounds \\
\addlinespace
Conflict & No two modules that declare a conflict, such as the magnifier and the minified view; no two placed outputs that overlap \\
\bottomrule
\end{tabular}
\end{table}

\paragraph{Personal limits.} Personal limits are more restrictive than the general limits. The general limits cannot possibly account for all wearers. For example, some wearers can be blinded by brightness that most people find acceptable, or a wearer with advanced field loss can have their entire central island covered by a moderate size panel. The planner determines these conditions based on symptoms and translates them to personal limits the headset can measure, e.g., maximum display brightness and maximum percentage of seeing field covered.

Personal limits may only be tighter than the general limits. The headset enforces $\min(u,u_w)$ for an upper bound $u$ and personal upper bound $u_w$ for wearer $w$. The headset enforces the maximum for lower bounds. LLM errors cannot loosen the general limits. The planner may immediately tighten a personal limit following a complaint and then ask the wearer if they would like to keep it. In contrast, the wearer's consent is always needed to loosen a limit. The brightness limit is also enforced on the final image, as the brightness of a frame is dependent on the scene.

\paragraph{Repair and fallback.} When a plan is rejected, the validator provides feedback on how to fix it. If the planner proposes a 4$\times$ magnification while the wearer is walking, the validator indicates that the maximum is 2$\times$, and the planner tries again. The planner gets two repair attempts for a new plan, and one for a revised plan. If the plan still fails the validator, the previous plan is used. For a first plan, the system falls back to a hand-written mode table if its output passes the validator, otherwise it falls back to a safe default of plain passthrough, plus a minified view for wearers with field loss while walking.

\subsection{On-Headset Execution}
\label{sec:executor}
Plans, once approved, are executed locally by the headset's executor without any additional interaction with the LLM. The situation check is used to find the best pipeline, and the pipeline is then applied on the video stream using fast and slow processing loops.

\paragraph{Situation check.} The situation check compares the sensor inputs with the playbook and modules. If there is a match in place or lighting with a playbook entry, that pipeline is used on the headset. If a module matches, that module is recommended to the wearer. If more than one match exists, the more specific entry takes precedence. For the pipeline to change on the display, a condition must be met and sustained for a specific amount of time to prevent flickering of the modification, such as when the wearer is temporarily in shade. An entry is validated again each time it is applied. If no entries are found, the headset defaults to the previous pipeline until it is no longer valid, then the headset switches over to the fallback while requesting a new one. This is run in the background. If it passes the validator limits, the pipeline is added to the playbook.

\paragraph{Fast and slow loops.} There is more than two orders of magnitude difference in latency of different modules (\cref{tab:blocks}). The fast loop processes sync modules on every frame, and the slow loop is for heavier modules, such as text recognition. Results from modules running on the slow loop are drawn by the fast loop on a single frame basis. Initially, modules run on the loop set in their manifest, but the planner can move them to the other loop, as long as they stay within the validator's latency constraints. Async modules take turns instead of running at the same time. For our tests we ran face detection, hazard detection and two resource-heavy filters on two laptop cores. Taking turns decreased the rate of dropped frames from between 2\% and 19\% across four runs to at most 0.2\%, and decreased the median age of hazard detection results when drawn from 208 to 157\,ms.

\paragraph{Hazard warnings.} Hazard detection is a module, and its warnings appear as highlights or as a hazard panel that names what the wearer may not see. While walking, the validator requires a hazard, cue or minification module for wearers with field loss (\cref{tab:constraints}), and hazard warnings are never offered as an option to turn off to save battery. Since hazard detection can take as long as a frame, it runs in parallel to the fast loop, which draws the latest warnings.

\paragraph{Headset and cloud.} Modules run on the headset, within latency constraints. If a better network connection is available, the planner may switch a module to its full version in the cloud. This module would have to be within the latency constraints defined by the validator, which takes network latency into account. At no point does the planner see the full camera stream, only a short description of the situation.

\subsection{Battery-Aware Trade-Offs}
\label{sec:battery}

A headset that turns off features to conserve power may turn off a feature that the wearer is currently using. We manage power using a two-level scheme.

\textbf{Small changes are made dynamically as needed, without turning any module off.} When the battery level drops or the headset temperature rises, playbook rules can scale back some parameters. Examples include, but are not limited to, increasing the threshold on the object detector (except for hazard detection), or running a lower priority module less often.

\textbf{Turning a module off is the wearer's choice.} The wearer is informed of the estimated remaining battery time on the HUD based on the following formula:
\begin{equation}
T(A) = \frac{E}{P_0 + \sum_{m\in A} P_m}.
\label{eq:battery}
\end{equation}
This is calculated from the remaining battery energy, $E$, the base power of the headset, $P_0$, and the average power of each active module $m$ in the set $A$, $P_m$, taken from its manifest. Since modules may share work, actual power usage is measured and used to adjust this figure. If the wearer feels the headset battery will not last the duration of their task, they can ask the system for additional time. The planner will list modules that could be turned off or used in a limited capacity, along with the time each would save. The wearer can then choose which module to alter. For example, to gain an extra 25 minutes of battery life, the wearer can choose to turn off the text panel module. The system will then run a safety check on the pipeline as it would on any other. Modules responsible for providing safety warnings cannot be turned off.

\subsection{Learning from Feedback}
\label{sec:feedback}

The validator is capable of determining whether a plan is viable. It is up to the wearer to determine if it is beneficial. The wearer can speak into the device to communicate with the planner. They can request to change rules, pick a module, ask for more battery time, etc.

Once they describe a problem, such as ``I can read the panel, but it only shows a few words at a time'', the planner receives both the report and the execution log. This contains facts known to the device such as which module was used, number of words and text size, coverage of display and level of screen brightness. Judgment of usability and effectiveness of the device falls upon the wearer.

A wearer can fix an issue on their current display through speech. Once the wearer reports a problem, the planner can make changes to fix it. If the wearer tells the planner that the screen is too bright, the planner will lower the brightness. The wearer can then select to have this done automatically when the device detects bright weather conditions. Once the wearer approves of this change, the playbook stores a rule, and the next time similar weather conditions occur, the situation check will automatically adjust screen brightness without the wearer having to report the issue again or calling the LLM. The planner can also learn from manual adjustments, since a wearer who makes the same change several times in similar conditions probably prefers it. Once confirmed, changes can be kept. The wearer can also review and revert any changes the system saved.

Wearers' preferences may also change over time as their vision deteriorates. This is especially true for wearers with retinitis pigmentosa and glaucoma. Therefore, the planner should change with the wearer. The headset will make suggestions as to when the wearer should visit their clinician once it identifies that their profile is out of date. This can be determined if the wearer frequently increases screen brightness over several weeks, for example. Once the profile has been updated, the planner can improve the wearer's presets, rules and personal limits as well.

\subsection{Flexibility}
\label{sec:flexibility}
The design of \frameworkName{} is highly flexible. All of its parts, including the modules, plans, rules and limits, are described as data. Hence, we can replace any component by modifying its description, and the LLM can make use of whatever is available.
\begin{enumerate}
\item When new and improved LLMs are available, they can also be swapped in. Models can be hosted on a headset, connected smartphone, or the cloud.
\item Each module in the system is registered over the Model Context Protocol (MCP), which acts as a mechanism to allow developers to publish their own modules. A module would be called by the LLM as a tool. If the validation check fails on the resulting plan, the LLM is informed of the validation check failures, and the display is left unchanged. If validation is successful, the display is updated. Disabling modules is much simpler, as validation checks would only be failed if the new configuration introduces a violation. Camera frames are never sent over MCP. The MCP tool interface can be replaced as well. \Cref{sec:mcp-test} tests how well the planner uses the server.
\item The fast and slow processing loops can be split into smaller parts and divided between the headset and a phone.
\item Similarly, limits in the validator are represented as data and can be easily modified in future versions without affecting the planner.
\end{enumerate}
This means each component of the system can be improved independently, without redesigning the entire system.

\subsection{Prototype}
\label{sec:prototype}
\frameworkName{} is a work in progress, and not all of the design above is built yet. The prototype we built runs in a simulation. It includes the user model, planning for one situation at a time, the general limits with repair and fallback, and revision from text complaints sent by the wearer. Software-based implementation and testing are done for the module registry, the suggestion rule and the fast and slow loops, with the trigger conditions drafted manually. \Cref{tab:built} lists out what is built and what is designed only.

\begin{table}[t]
\caption{What the prototype implements, in simulation, and what is designed only.}
\label{tab:built}
\small
\begin{tabular}{@{}p{.2\linewidth}p{.33\linewidth}p{.37\linewidth}@{}}
\toprule
 & \textbf{Built} & \textbf{Designed only} \\
\midrule
User model & Symptom profile, field map, anchors & Tracking vision changes over time \\
\addlinespace
Modules & 21 modules with manifests and measured latency, served over MCP & Trigger conditions written by the LLM, power draw \\
\addlinespace
Planning & One pipeline per situation; suggestion rule & Playbook of presets and rules; the LLM choosing loops \\
\addlinespace
Guardrails & General limits, repair, fallback & Personal limits \\
\addlinespace
Execution & Fast and slow loops & Situation check, cloud versions \\
\addlinespace
Battery & None & Automatic adjustments, time estimate and trade-offs, simulated at first \\
\addlinespace
Feedback & Text complaints and execution log revise the pipeline & Speech; learning from manual adjustments; lasting corrections \\
\bottomrule
\end{tabular}
\end{table}

\section{Evaluation in Simulation}
\label{sec:cases}

Using the prototype, we play everyday first person video clips for ten simulated patients to estimate how often they would be unable to make out what is in front of them. 
\subsection{Everyday Video}
Home scenes are sourced from the Charades-Ego dataset~\cite{Sigurdsson2018CharadesEgo}, in which participants take first person videos of home activities. Street scenes are from the head-mounted camera footage of participants taking walks as part of the SANPO dataset~\cite{Waghmare2025SANPO}. Out of 63 video clips, 32 are used to select presets and 31 clips (16 home, 15 street) to test them. The two sets share no person or walk. One of the test street clips is not used because there is nothing to find.

Each clip is given a light level from 3 to 20,000\,lux. Dim or night scenes are created by darkening the video and adding noise. We describe the following five situations: in place and walking in normal lighting, in place and walking in dim lighting (below 50\,lux), and walking in bright sunlight. We label each clip's situation by hand. One frame per second is extracted from each clip, cropped to match the 60$^\circ\times$40$^\circ$ field of view of the headset, and scored if it contains something to find. This results in 715 seconds in the first set of video clips and 664 in the second.

\subsection{Simulated Patients}
\begin{figure}[t]
  \centering
  \newcommand{\fieldpanel}[5]{\begin{scope}[shift={(#1,#2)}]
    \begin{scope}\clip (-30,-20) rectangle (30,20); #4\end{scope}
    \draw[gray] (-30,-20) rectangle (30,20); \draw[orange,line width=.9pt] #5;
    \node[font=\sffamily\scriptsize,anchor=south] at (0,19) {#3};\end{scope}}
  \begin{tikzpicture}[x=.0245cm,y=.0245cm]
    \fieldpanel{0}{0}{P1}{\fill[even odd rule] (-30,-20) rectangle (30,20) (0,0) circle (20);}{(-14.1,-14.1) rectangle (14.1,14.1)}
    \fieldpanel{66}{0}{P2}{\fill[even odd rule] (-30,-20) rectangle (30,20) (0,0) circle (8);}{(-5.6,-5.6) rectangle (5.6,5.6)}
    \fieldpanel{132}{0}{P3}{\fill[even odd rule] (-30,-20) rectangle (30,20) (0,0) circle (4);}{(-2.8,-2.8) rectangle (2.8,2.8)}
    \fieldpanel{198}{0}{P4}{\fill (0,0) circle (5);}{(-10,5.5) rectangle (10,14.5)}
    \fieldpanel{264}{0}{P5}{\fill (0,0) circle (10);}{(-10,10.5) rectangle (10,19.5)}
    \fieldpanel{0}{-56}{P6}{\fill (-30,0) -- (-5,0) arc (180:360:5) -- (30,0) -- (30,-20) -- (-30,-20) -- cycle;}{(-12,1) rectangle (12,17)}
    \fieldpanel{66}{-56}{P7}{\fill (-12,6) circle (5) (9,-5) circle (6) (16,10) circle (4);}{(-5,-8) rectangle (3,14)}
    \fieldpanel{132}{-56}{P8}{}{(-12,-16) rectangle (12,0)}
    \fieldpanel{198}{-56}{P9}{}{(-12,-16) rectangle (12,0)}
    \fieldpanel{264}{-56}{P10}{}{(-12,-16) rectangle (12,0)}
  \end{tikzpicture}
  \Description{Ten small maps of the 60 by 40 degree display, one per simulated patient, showing where vision is intact (white) or lost (black), with an orange rectangle marking the main placement anchor. P1 to P3 keep central islands of shrinking size, P4 and P5 have central blind spots, P6 has lost the lower half except the center, P7 has three scattered patches, and P8 to P10 have full fields.}
  \caption{Visual fields of the ten simulated patients over the 60$^\circ\times$40$^\circ$ display (white: seen; black: lost, a loss of 35\,dB) with the main placement anchor in orange.}
  \label{fig:fields}
\end{figure}
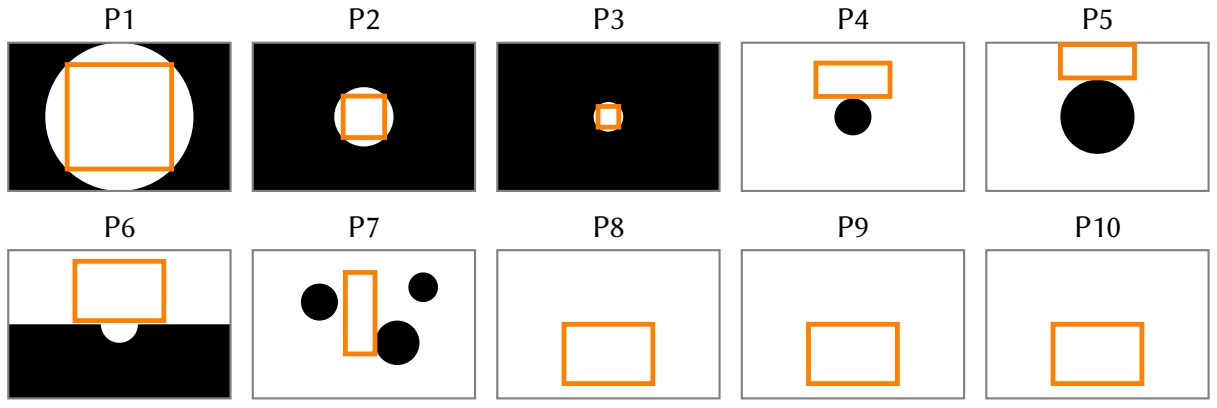

The simulated patients represent mild to severe cases of common low vision causes. They are not real patients, and we designed their profiles ourselves. Three have tunnel vision from retinitis pigmentosa, two have macular degeneration, and the others have glaucoma, diabetic retinopathy, a dense cataract, optic atrophy and achromatopsia (\cref{tab:patients,fig:fields}). They differ in visual field, visual acuity, contrast and glare sensitivity, and night blindness.

\begin{table}[t]
\centering
\caption{Simulated patients. Acuity is in logMAR. CS loss is the loss of contrast sensitivity in log units.}
\label{tab:patients}
\footnotesize
\setlength{\tabcolsep}{3pt}
\begin{tabular}{@{}lllrrl@{}}
\toprule
ID & Condition & Visual field & Acuity & CS loss & Other \\
\midrule
P1 & RP, early & 20$^\circ$ radius & 0.1 & 0.3 & night \\
P2 & RP, advanced & 8$^\circ$ radius & 0.2 & 0.7 & glare, night \\
P3 & RP, severe & 4$^\circ$ radius & 0.5 & 0.7 & glare, night \\
P4 & AMD, moderate & 5$^\circ$ central loss & 0.8 & 0.7 & -- \\
P5 & AMD, advanced & 10$^\circ$ central loss & 1.0 & 0.7 & glare \\
P6 & Glaucoma & lower half lost & 0.1 & 0.3 & glare \\
P7 & Diabetic retinopathy & three patches lost & 0.4 & 0.7 & -- \\
P8 & Dense cataract & full & 0.5 & 1.2 & glare \\
P9 & Optic atrophy & full & 1.0 & 0.7 & -- \\
P10 & Achromatopsia & full & 0.9 & 0.7 & glare \\
\bottomrule
\end{tabular}

\smallskip
RP: retinitis pigmentosa. AMD: age-related macular degeneration. Other: sensitivity to glare, night blindness.
\end{table}

\subsection{Perceptual Simulator}
The simulator generates the image that the patient sees. In Peli's sense~\cite{Peli1990}, this is the image a person with normal vision would need to see to get the same information. It assumes that the patient is looking at the center of the display. Then three adjustments are made to the image's luminance:
\begin{itemize}
\item \textbf{Glare.} For patients with glare sensitivity, the image is overlaid with a veil of light amounting to 30\% of the local luminance, averaged with a Gaussian of 8$^\circ$ standard deviation.
\item \textbf{Adaptation.} For all patients, contrast sensitivity falls with the square root of the luminance below 10\,cd/m$^2$. Patients with night blindness lose a further log unit of contrast sensitivity for each log unit below 3\,cd/m$^2$.
\item \textbf{Contrast threshold.} The image is divided into octave bands with differences of Gaussians, and Peli's local band-limited contrast~\cite{Peli1990} is computed in each band. Detail whose contrast is greater than the patient's contrast threshold $1/(S(f)\,m(x))$ is maintained, where $S$ is the patient's contrast sensitivity function and $m(x)=10^{-D(x)/10}$ converts the field loss $D(x)$ in dB at location $x$ into a sensitivity factor. Where the visual field is lost, only a heavily blurred residual remains. Following Thompson et al.\ and Chung and Legge~\cite{Thompson2017,Chung2016}, the contrast sensitivity function is a normal one shifted by the patient's acuity and contrast sensitivity: a log-parabola whose peak is lowered by the patient's loss of contrast sensitivity and whose high-frequency cut-off is set by acuity ($30\cdot10^{-\text{logMAR}}$\,c/deg).
\end{itemize}

Similarly to OpenVisSim~\cite{Jones2020OpenVisSim}, our simulator uses visual field maps to degrade the displayed image. We do not use a vision--language model to determine what the patient would see. Natalie et al.\ found that such a model agreed only moderately with 40 people with low vision (0.59 on a scale of 0 to 1), rising to 0.70 when it saw examples of each person's earlier answers~\cite{Natalie2025VLMsim,Natalie2025NotThereYet}. We do not have previous answer samples for our simulated patients, and as such we measure what remains readable or detectable in the simulated view.

\subsection{Measures}
An object detector, YOLOX-S~\cite{Ge2021YOLOX}, and a text reader, RapidOCR~\cite{RapidOCR}, stand in for the patient. The initial detector and reader output on the original frame represent what there is to see. Both algorithms are then run on the simulated frame. An object counts as seen if the detector finds the same class of object in the same location as before, including within any zooming or magnifying windows. Similarly, the text reader must read the text in either the frame or a text panel. Boxes and outlines can cause false detections even with normal sight, so where plans include them, frames are scored again once they have been removed. Panels stay in place, since they do cover the scene.

We report three measures:
\begin{itemize}
\item An \emph{unusable} second is defined as a second in which a patient can correctly perceive less than 50\% of the objects and text. With normal sight, 4\% of seconds would be unusable, hence this value serves as a lower threshold for this methodology.
\item \emph{Interventions} are triggered by 3 consecutive seconds of unusable view, since the wearer would then need to change something on the headset.
\item \emph{Missed hazards} are defined as situations in which the patient neither sees nor reads the label of a person, vehicle, or dog on a hazard panel.
\end{itemize}
The 50\% cut-off is varied in the results, but the 3-second cut-off is not. Differences in results are presented with 95\% confidence intervals based on resampling patients and clips.

To test the feedback loop of our system, the simulated patient provides feedback after 3 unusable seconds, stating one of three fixed phrases relating to lighting. At most two plan revisions are allowed per situation. For simplicity and repeatability, fixed phrases were used in place of an LLM to represent the patient's complaints~\cite{Kyung2025PatientSim}.

\subsection{Conditions}
We compare six setups:
\begin{enumerate}
\item The \emph{plain view} displays the image captured by the camera without any image processing.
\item The \emph{indoor preset} keeps the patient's settings for a normally lit room on all day.
\item The \emph{mode table} switches between hand-written settings for five situations in the style of commercial devices. It uses a minified view for tunnel vision when walking, low-light settings for night blindness and glare suppression in daylight. It also adds contrast enhancement, edge enhancement, and a text or hazard panel depending on the activity.
\item \emph{LLM plans} switch between five plans the LLM wrote prior to the replay. Each plan was validated and corrected at most twice.
\item The \emph{best single preset} is determined prior to the test by trying possible presets in the simulator and remains the preset throughout the day.
\item The \emph{best preset per situation} is also chosen in the simulator, but switches presets depending on the situation.
\end{enumerate}

For the latter two, nine presets per patient were assessed every fourth second of the first clip set, which included the five mode table settings, plain view, minified view both with and without the patient's basic settings, and low-light boost. Presets were validated in every situation to be eligible for use. We added this rule after a first scoring of the test set, when presets for patients P4 and P7 violated rules for walking. We then chose presets again for these two using the first set only, resulting in an average unusable time score difference of 0.1 points.

\paragraph{Planner and hardware.} The planner was Qwen3-4B-Instruct-2507~\cite{Qwen3}, quantized to 4 bits, and executed using llama.cpp~\cite{llamacpp} on 4 cloud CPU cores (temperature 0). The replay uses the modules in \cref{tab:blocks}, without turn-taking (\cref{sec:executor}). To evaluate system metrics, we replayed eight street clips in real time on a laptop (Apple M2) in a container with CPU and memory limits and no GPU, to simulate a headset's resources. We measured the time taken by each frame, the share of dropped frames, the time to switch presets and the peak memory.

\section{Results}
\label{sec:results}
\label{sec:mcp-test}
These are initial results from ten simulated patients on recorded video. No one with low vision has used the system yet, and it has not run on a headset.

\begin{table}[t]
\centering
\caption{Results on 30 new clips (664 seconds per patient), averaged over ten simulated patients. Time unusable is also split into the three patients with tunnel vision, the one with lower-field loss and the other six. Interventions are per 10 minutes. Missed is the share of people, vehicles and dogs neither seen nor named.}
\label{tab:everyday}
\footnotesize
\setlength{\tabcolsep}{3pt}
\begin{tabular}{@{}lrrrrrr@{}}
\toprule
 & \multicolumn{4}{c}{Time unusable (\%)} & Interv. & Missed \\
\cmidrule(lr){2-5}
Condition & All & Tunnel & Lower & Other & & (\%) \\
\midrule
Plain view & 52.3 & 82.0 & 69.3 & 34.6 & 32.4 & 49.7 \\
Indoor preset & 49.1 & 82.0 & 69.3 & 29.3 & 30.6 & 46.3 \\
LLM plans & 42.2 & 51.9 & 72.1 & 32.3 & 29.1 & \textbf{15.2} \\
Mode table & 35.9 & 41.6 & 71.4 & 27.2 & 27.1 & 19.7 \\
Best single preset & 26.3 & 31.5 & \textbf{11.4} & 26.2 & 22.8 & 16.5 \\
Best preset per situation & \textbf{23.4} & \textbf{25.9} & \textbf{11.4} & \textbf{24.2} & \textbf{21.4} & 17.4 \\
\bottomrule
\end{tabular}
\end{table}

\paragraph{Fitting and switching presets.} With the plain view, the patients could not make out enough of the scene in about half of all seconds (52.3\%, \cref{tab:everyday}). A preset meant for a normally lit room, left on all day, changed little (49.1\%). Choosing the preset for each patient helped much more. The best single preset left 26.3\% of the time unusable, 22.8 points less than the indoor preset (95\% confidence interval, CI, 8.2 to 41.2). Switching presets with the situation lowered this to 23.4\%, a smaller gain of 2.9 points (CI 1.0 to 5.1) that remained when we made the 50\% cut-off stricter or more lenient.

Most of the improvement came from the four patients with tunnel vision or lower-field loss. Interventions became less frequent but did not disappear. The best preset per situation required 21.4 per 10 minutes, compared with 32.4 for the plain view (CI of the difference 0.6 to 21.5).

\paragraph{LLM-written plans.} The LLM's plans did worse than the hand-written mode table. They left 42.2\% of the time unusable, against 35.9\% (CI of the difference 0.6 to 14.2 points), even though every plan had passed the validator. They missed the fewest hazards, but often only because a panel named a hazard that the patient could not see. Revising the plans after complaints reduced the time unusable by 1.8 points on the first set of clips, which is not conclusive (CI $-1.0$ to 5.4).

In a separate test, the LLM set up the display through the MCP server from one sentence by the wearer. The result met criteria that we had fixed beforehand in 19 of 24 runs, with each of two versions of the server. In one of the successful runs, however, the LLM also claimed to read a drug name and a dose from a pill bottle, although it had no image.

\paragraph{System metrics.} With four laptop cores, the system kept up with video at 30 frames per second. The median time per frame was 12.4\,ms with the mode table and 10.7\,ms with the LLM's plans, and at most 0.5\% of frames were dropped for any patient. With two cores, 13.7\% and 7.5\% were dropped on average, and with one core about half. In an earlier session, however, 13.5\% were dropped for one patient even with four cores, and we did not find the cause. Switching presets took at most 64\,ms, and memory use peaked at 401\,MB.

\paragraph{Limits of these results.} The simulator has not been checked against real patients, and we used it both to choose the best presets and to score them. We labeled the situation of each clip by hand, so the results assume that the headset always recognizes it correctly. We have not yet measured CPU use, power draw, how the system metrics change as a video plays, or the home clips on the laptop.

\section{AI Disclosure}
Generative AI assisted in the creation of code and figures related to this work and to search and summarize literature. It also drafted text, including the Results section and parts of other sections.

\section*{Code and Data}
The system, simulator, simulated patients, list of video clips, result logs and the scripts that produce every table and figure in this paper will be released with the final version.

\bibliographystyle{ACM-Reference-Format}
\bibliography{refs}
\end{document}